# Full temporal response encoding for multistate microwave frequency sensing in a Brillouin photonic link

Mingxin Du, Jiarong Liu, Zheng Hu, Zhe Sun, Ye Zheng, Kanzhong Yao, Jun Tan, Ya Jin, and Sha Zhu

***Abstract*—A swept-probe stimulated Brillouin scattering (SBS) link maps a microwave tone into a temporal waveform. We investigated how the choice of time reference affects frequency-state identification from one complete chirp period. At a nominal radio-frequency (RF) input of 10 dBm, zero-lag Pearson correlation correctly assigned 63 of 70 records from seven tones spanning 3–16 GHz when records were aligned within known frequency classes. A common reference selected from training records alone gave 12/70. In a separate five-state sequence near 12 GHz with 50 MHz nominal spacing, bounded-lag waveform correlation identified the cyclic state in 75/225 windows and a random forest in 191/225. Each classifier was tested on one held-out record at a time. The recordings contained no absolute state marker. During programmed hopping, we tracked changes in the leading template and its score margin using 20 μs windows advanced in 5 μs steps. These measurements quantify the dependence of waveform classification on registration and readout.**

This work was supported by the National Natural Science Foundation of China under Grant 62505310, by the Natural Science Foundation of Tianjin Municipality under Grant 25JCLQJC00130.The project was also partially supported by Fund of State Key Laboratory of Photonics and Communications, P. R. China (Corresponding author: Ya Jin.)

Mingxin Du, Jiarong Liu, Zheng Hu, Ya Jin, and Sha Zhu are with the National Key Laboratory of Semiconductor Laser, Institute of Intelligent Photonics, Nankai University, Tianjin 300071, China. Mingxin Du and Sha Zhu are also with the Academy for Advanced Interdisciplinary Studies, Nankai University, Tianjin 300071, China. (e-mail: mingxindu@mail.nankai.edu.cn;jiarongliu@mail.nankai.edu.cn; 1120250283@mail.nankai.edu.cn;jinya@nankai.edu.cn; zhusha@nankai.edu.cn ).

Zhe Sun, Ye Zheng, and Kanzhong Yao are with the Institute of Artificial Intelligence (TeleAI), China Telecom, Shanghai 200232, China. (e-mail: sunzhe@nwpu.edu.cn;zhengy74@chinatelecom.cn; yaokz1@chinatelecom.cn; )

Jun Tan is with HeXing GuangLian Technology Co., Ltd, Shanghai 200232, China. (e-mail: tanjun@histarlink.cn ; )

## I. INTRODUCTION

Microwave frequency sensing is essential for radar, electronic reconnaissance, broadband instrumentation, and integrated sensing and communication [1],[2],[3],[4]. Microwave photonics supports these applications through wide processing bandwidth, low optical transmission loss, immunity to electromagnetic interference, and flexible signal processing in the optical domain [5], [6], [7]. Stimulated Brillouin scattering (SBS) is particularly useful when high spectral selectivity is required, owing to its narrow and tunable gain spectrum [8], [9], [10]. Microwave photonic systems have enabled coherent radar [11], [12], microwave photonic filtering [13], integrated radio-frequency (RF) front ends [5], [14], dynamic frequency identification [15], [16], and real-time spectrum sensing and analysis [17], [18], [19]. As sensing systems operate over wider bands and on shorter time scales, their performance increasingly depends on how effectively the receiver extracts frequency information from the detected waveform.

Frequency-to-time mapping (FTTM) makes that information accessible in the timing of a detected feature [20]. In an SBS link, the input microwave frequency sets the optical frequency of a pump sideband. The swept probe experiences Brillouin gain when its frequency offset from the sideband satisfies the resonance condition, so the input frequency determines when the mapped feature appears. This principle has been extended to joint angle and frequency sensing [21], multiple-frequency identification [22], two-dimensional information mapping [23], bandwidth extension [24], reference-free detection [25], and multidimensional spectrum measurement [26]. Optical resonators and combined mappings have also been used for microwave frequency identification [27], [28], [29]. Our earlier study used folded-waveform template matching to identify two predefined states from short observation windows [30]. Chen *et al.* [31] used cross-correlation to locate mapped pulses, including those associated with simultaneous inputs. In addition to feature timing, the SBS trace contains an envelope, relative extrema, slopes, and local oscillations. These features can inform the state decision if they recur across acquisitions.

Microwave photonic measurement has also advanced through joint angle and frequency estimation [32], ensemble and deep learning [33], [34], time–frequency analysis [35], learning-assisted receiver linearization [36], integrated transceivers [37], frequency–spatial compressed sensing [38], RF channelization [39], and multiple FTTM curves [40]. At the optical front end, frequency interleaving [41], on-chip electro-optic comb generation [42], programmable photonic integrated circuits [43], soliton-comb filtering [44], and reconfigurable silicon microwave photonic filters [45] provide routes to wider bandwidth and reconfigurable operation. In the SBS system considered here, the pump-sideband position determines where the swept probe encounters the narrow Brillouin response. Electro-optic transfer, residual spectral components, and square-law photodetection help shape the detected waveform. Comparing the resulting features across records requires a common coordinate. In structural dynamics, rationally sampled Stockwell analysis enables such comparisons by placing records of different lengths on the same frequency grid [46]. In the SBS receiver, local time within each 5 μs probe chirp provides a common axis for comparing repeated responses.

In this work, we experimentally investigate multistate microwave frequency sensing using the full temporal response of a Brillouin photonic link. Building on our two-state study [30], we fold successive probe chirps onto a common time axis and compare each fold with calibrated single-tone templates by normalized correlation. This comparison retains the envelope and local oscillations alongside peak timing. In the seven-state test spanning 3–16 GHz, each test record is excluded from its class template. Correlation correctly assigns 63 of 70 records when the known class guides alignment and 12 of 70 when a common reference is selected from training records alone. In a separate five-state sequence near 12 GHz with 50 MHz nominal spacing, bounded-lag correlation and a random forest correctly identify the cyclic state in 75 and 191 of 225 held-out windows, respectively. Programmed frequency hopping further examines how the gap between the two leading correlation scores reveals competition among calibrated states as the input changes. These measurements connect the frequency-dependent structure of the SBS waveform to the registration and readout conditions that determine its usefulness for state identification. For microwave channel monitoring, the findings identify reproducible temporal alignment as a requirement for transferring waveform calibration to unknown inputs and show how correlation margins can help interpret ambiguous state decisions.

## II. PRINCIPLE AND EXPERIMENTAL METHOD

A narrow-linewidth laser (NKT Photonics) supplies both the pump and the swept probe. In the probe branch, a linear microwave chirp drives a phase modulator (PM). At local time $\tau$ within one period $T$, the instantaneous drive frequency is $f_s(\tau) = f_{\text{start}} + k\tau$, where $f_{\text{start}}$ is the starting frequency and $k$ is the chirp rate. The optical probe field is

$$E_{pr}(t) = E_{pr,0} \exp\left\{ j\left[ 2\pi f_0 t + \beta_s \cos\phi_c(t) \right] \right\}. \tag{1}$$

where $E_{\text{pr},0}$ is the probe amplitude, $f_0$ is the optical carrier frequency, $\beta_s$ is the phase modulation index, and $\varphi_c(t)$ is the chirp phase. The Jacobi–Anger expansion gives sideband amplitudes proportional to $J_n(\beta_s)$, the Bessel function of the first kind of order $n$. The first-order sidebands sweep across the Brillouin response. The probe drive swept from 0 to 18 GHz in 5 μs, giving $k$ = 3.6 GHz/μs. In the pump branch, the microwave input at frequency $f_u$ drives a dual-drive Mach–Zehnder modulator (DDMZM) in a single-sideband configuration. Retaining the carrier and the selected first-order sideband gives

$$E_p(t) \approx A_0 e^{j2\pi f_0 t} + A_1 e^{j2\pi (f_0 + f_u) t}. \tag{2}$$

where $A_0$ and $A_1$ are the complex amplitudes of the pump carrier and retained sideband. Varying $f_u$ shifts the sideband relative to the fixed carrier. The pump and probe counter-propagate in 2 km of single-mode fiber (SMF) and interact through backward SBS. The Brillouin frequency shift is approximately $f_{\text{B}} = 2n_{\text{eff}}v_{\text{a}}/\lambda_0$, where $n_{\text{eff}}$ is the effective refractive index, $v_{\text{a}}$ is the acoustic velocity, and $\lambda_0$ is the vacuum wavelength. At a pump–probe frequency detuning $f$, the small-signal Brillouin gain coefficient is

$$g_B(f) = \frac{g_{B,0}}{1 + \left[ \dfrac{2(f - f_B)}{\Delta f_B} \right]^2}. \tag{3}$$

where $g_{\text{B},0}$ is the peak gain coefficient and $\Delta f_{\text{B}}$ is the full width at half maximum of the gain spectrum. For an undepleted pump, the probe power after an interaction length $L$ is approximately

$$P_s(z, f) \approx P_s(0, f) \exp\left[ \frac{g_B(f) P_p L_{eff}}{A_{eff}} \right]. \tag{4}$$

where $P_{\text{p}}$ is the pump power, $A_{\text{eff}}$ is the effective mode area, and $L_{\text{eff}}$ is the effective interaction length. Equation (4) is evaluated at $z = L$ and omits passive attenuation of the probe. The pump carrier and its retained sideband generate Stokes gain resonances at the optical frequencies

$$\begin{cases} f_{g,0} & = & f_0 - f_B \\ f_{g,u} & = & f_0 + f_u - f_B \end{cases}. \tag{5}$$

As the probe sidebands sweep across these resonances, the pump carrier produces a reference feature and the pump sideband produces a frequency-dependent feature. Their nonnegative temporal separation $\Delta t$ follows the two-branch mapping

$$\Delta t = \begin{cases} \dfrac{f_u}{k}, & 0 < f_u \le f_B, \\ \dfrac{2f_B - f_u}{k}, & f_B < f_u < 2f_B. \end{cases} \tag{6}$$

The measured Brillouin shift was $f_{\text{B}} \approx 10.83$ GHz. For the sidebands in (2), the ideal domain of (6) is $0 < f_u < 2f_{\text{B}} \approx 21.66$ GHz. Frequencies $f_u$ and $2f_{\text{B}} - f_u$ give the same feature separation. For example, 9.66 and 12.00 GHz give the same ideal delay, although only 12.00 GHz was included in the calibration. On either branch the slope magnitude is $1/k$, corresponding to 13.9 ns for a 50 MHz step. Square-law photodetection gives the current $i(t, f_u) = R|E_{\text{out}}(t, f_u)|^2$, where $R$ is the photoreceiver responsivity and $E_{\text{out}}$ is the optical field at its input. Beating among the detected optical components, the complex SBS response, polarization, and the receiver bandwidth shape the trace around the mapped features. Each template captures the response of this optical and electrical path at its calibration setting.

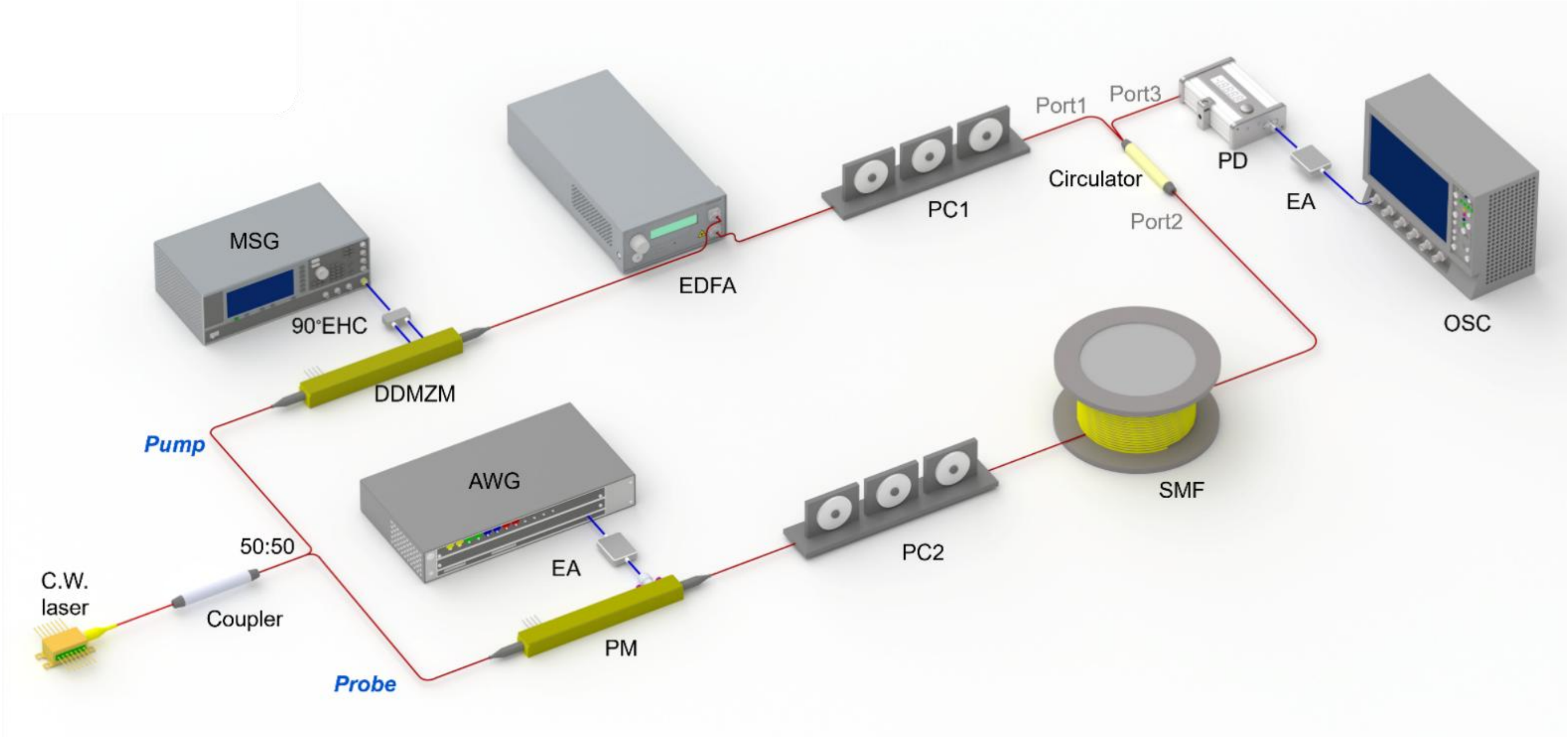

Fig. 1. Experimental Brillouin photonic link for microwave frequency state identification. The pump branch contains the DDMZM and EDFA, while the probe branch contains the chirp driven PM. The two fields counter-propagate through the SMF before photodetection and waveform acquisition. CW laser, continuous wave laser; MSG, microwave signal generation function; AWG, arbitrary waveform generator; PM, phase modulator; DDMZM, dual drive Mach–Zehnder modulator; EHC, electrical hybrid coupler; EA, electrical amplifier; PC, polarization controller; EDFA, erbium doped fiber amplifier; SMF, single mode fiber; PD, photodetector; OSC, oscilloscope.

Fig. 1 shows the experimental link. A continuous-wave laser near 1550 nm supplies the pump and probe branches. An arbitrary waveform generator (AWG, Keysight M8195A) generates the probe drive, which is amplified before reaching the PM. The source output of a network analyzer (Keysight E8361C) drives the DDMZM through a 90° electrical hybrid coupler. Polarization controllers adjust the fields before they enter the SMF. A photoreceiver (Thorlabs RXM40AF) detects the probe, and a digital oscilloscope (Teledyne LeCroy SDA 830Zi-A) records the waveform. In the principal measurements, the erbium-doped fiber amplifier (EDFA) output was approximately 25 dBm, the pump and probe powers were 12.95 and 12.45 dBm, respectively, the nominal microwave input was 10 dBm, and the DDMZM bias was 4.56 V. The optical power at the photoreceiver input was 6.18 dBm. The seven-state records (200 μs) and the neighboring-frequency repeat records (1 ms) were sampled at 1 GSa/s. The longer neighboring-state records (10 ms) and the hopping and optical-control records (20 ms) were sampled at 500 MSa/s.

Let $\tau$ denote local time within the 5 μs probe chirp. Folding superposes successive periods on this time axis. For an average formed after cycle-by-cycle registration,

$$\bar{x}(\tau) = \frac{1}{M} \sum_{m=0}^{M-1} x_m(\tau + \delta_m). \tag{7}$$

where $x_m$ is cycle $m$, $\delta_m$ is its shift, and $M$ is the number of cycles. The seven-state records each span 40 nominal chirps. We took elapsed time from the first oscilloscope timestamp modulo 5 μs, averaged voltages in 1000 bins of 5 ns and then registered each record fold. The stored files contained one amplitude channel. In [30], folds were min–max scaled before Pearson comparison. For an observed fold $z$, the score of a candidate template is

$$C_i = \max\nolimits_{-L \le \ell \le L} \rho\left(z, s_i^{(\ell)}\right). \tag{8}$$

where $\rho$ is the Pearson correlation, $s_i^{(\ell)}$ is template $i$ shifted by $\ell$ bins, and $L$ is the maximum scoring lag. The receiver returns the label with the highest $C_i$ and the margin $\Gamma = C_{\text{best}} - C_{\text{second}}$. For Fig. 4, $L = 0$ after registration. Each reference is the arithmetic mean of the eligible registered voltage folds. Scoring uses the dot product of the centered observation and reference divided by the product of their Euclidean norms. The reference templates remain fixed while the test observations are scored.

We recorded ten 200 μs traces at each of 3, 5, 7, 9, 12, 14 and 16 GHz in one campaign. For Fig. 4, the known frequency selected the group in which each fold was circularly aligned to a representative record (medoid). We then excluded each test fold from its class template, leaving nine folds for that template and ten for each of the other six. The test label was therefore available during registration.

To assess registration without the test label, we held out one record before selecting a common reference from the other 69. For each training fold we found its maximum circular correlation with each of the other training folds and averaged those correlations. The fold with the largest mean served as the reference for all training and test folds in that trial. We built seven templates from the aligned training folds and scored the test fold at zero lag. Two controls used the same folds and templates. One compared positive-peak positions by circular distance. The other compared four quarter-period mean amplitudes of centered, peak-normalized folds by Euclidean distance.

The measurements near 12 GHz used two sets of records. Three repeat sweeps over seven static frequencies supplied the 21 traces for Figs. 5(a) and 5(b). Separately, a sequence cycled through five settings from 11.90 to 12.10 GHz in 50 MHz steps. Each of the five 10 ms traces was consistent with one cycle of five 2 ms dwells. We inferred the dwell boundaries and aligned the sequence across records. The resulting labels S1–S5 preserve cyclic order. The absolute frequency corresponding to S1 was unmarked.

We excluded 100 μs at each end of a dwell, leaving nine nonoverlapping 200 μs windows per state per record. In each of five trials, four records supplied 180 training windows and the fifth supplied 45 test windows. The cyclic alignment was inferred across the acquisitions before these splits. The random forest used 500 trees and 119 features per window, including amplitude quantiles, spectral-band powers and autocorrelations.

Waveform matching used the same windows and splits. Each window contained 40 chirps of 2500 samples at 500 MSa/s. After centering and peak normalization, we aligned the chirps to their evolving mean in four iterations of circular correlation over ±300 samples (±0.60 μs). Each template was formed by averaging 36 training folds with equal weights. We scored the test folds both at zero lag and over ±300 samples. In a separate hopping experiment (Fig. 6), we analyzed ten 20 ms records in 20 μs windows advanced by 5 μs. The oscilloscope files contained no synchronized RF transition marker.

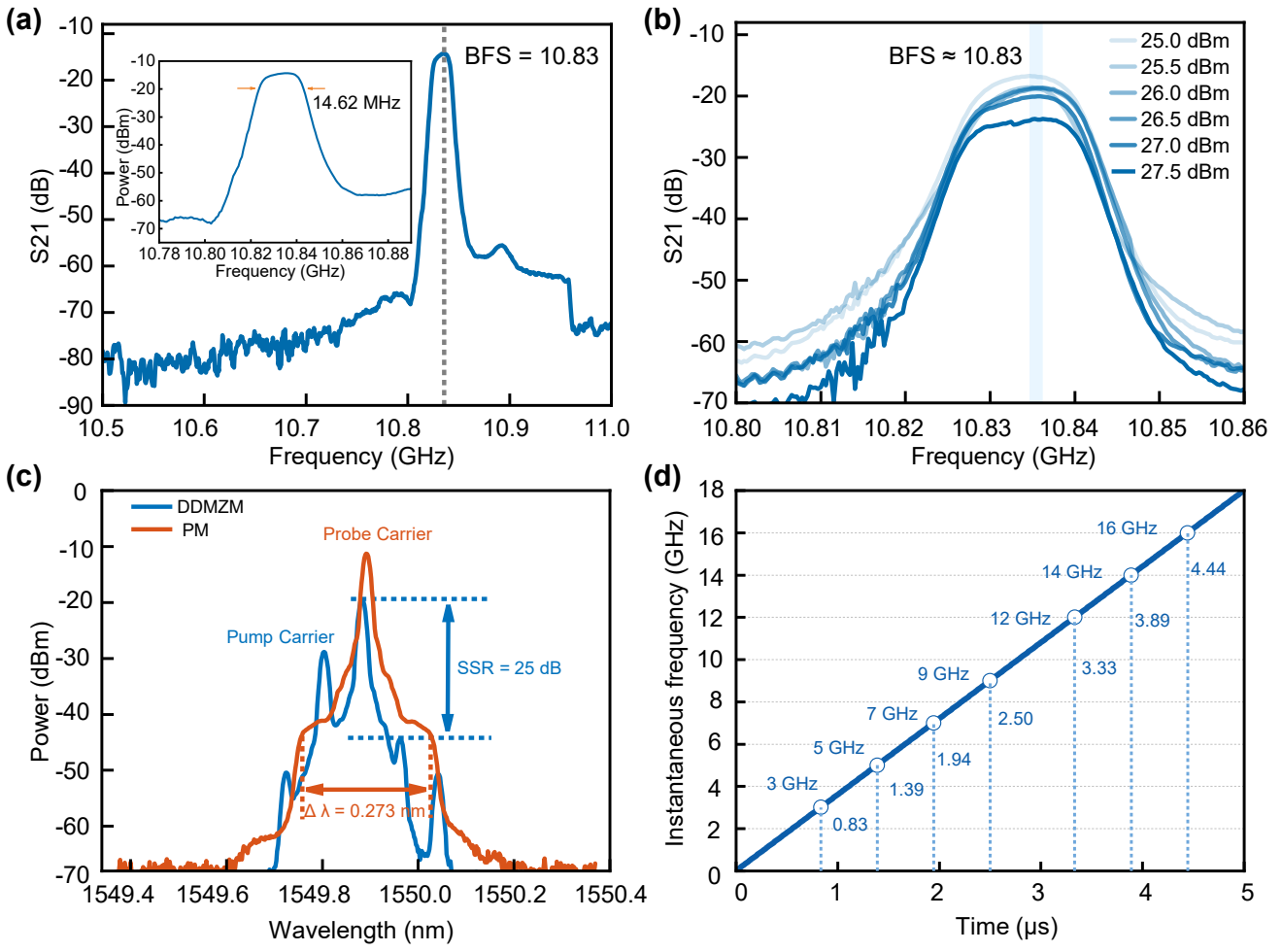

Fig. 2. Optical characterization of the Brillouin photonic link. (a) Measured microwave photonic response and enlarged SBS resonance, showing a Brillouin frequency shift of approximately 10.83 GHz and a 3 dB bandwidth of 14.62 MHz. (b) Responses measured at EDFA output powers from 25.0 to 27.5 dBm. (c) Pump and probe spectra, showing approximately 25 dB suppression of the unwanted pump sideband and a probe span of about 0.273 nm. (d) Programmed instantaneous drive frequency over one 5 μs sweep; markers indicate the local chirp times corresponding to the seven representative microwave frequency states.

## III. RESULTS AND DISCUSSION

The measurements in Fig. 2(a)–(d) establish the optical and temporal conditions used to generate the frequency-dependent waveform. Fig. 2(a) shows the microwave photonic response measured with a vector network analyzer (Keysight Technologies: E8361C). The enlarged SBS resonance is centered at a Brillouin frequency shift of approximately 10.83 GHz and has a 3 dB bandwidth of 14.62 MHz. This narrow response provides the spectral selectivity required for mapping the pump sideband associated with the microwave input onto the swept probe. Fig. 2(b) compares responses at EDFA output powers from 25.0 to 27.5 dBm. Although the interaction amplitude and profile evolve with optical power, the resonance center remains near 10.83 GHz over the tested power settings. This scan characterizes the dependence of the SBS response on optical excitation. The frequency-state classification measurements used a fixed nominal RF input power of 10 dBm. Fig. 2(c) presents the pump and probe spectra recorded with an optical spectrum analyzer (Yokogawa Electric Corporation: AQ6370D). The DDMZM suppresses the unwanted pump sideband by approximately 25 dB, whereas the phase-modulated probe spans about 0.273 nm. Fig. 2(d) shows the programmed linear chirp from 0 to 18 GHz over each 5 μs period. The markers indicate the local times at which the programmed chirp passes through the seven representative microwave frequencies, specifying their positions on the applied sweep. These measurements define the optical operating conditions and probe time axis used to examine the temporal signatures in Fig. 3.

Fig. 3 traces how these spectral conditions are expressed in the time domain. In Fig. 3(a), two shaded intervals are selected from a longer oscilloscope record, and each interval covers one 5 μs probe period. The dominant SBS feature and its surrounding oscillations recur at similar relative locations in the two intervals, showing periodic recurrence within the recorded trace before folding or comparison. Fig. 3(b) places one period from each of the seven representative input states on a vertically offset scale. As the microwave frequency changes, the dominant feature moves while the envelope, relative peak and valley amplitudes, and local oscillatory pattern evolve. Because the optical link and acquisition settings remain unchanged, these differences indicate that the input frequency affects both the temporal position and the shape of the detected response.

Fig. 3(c) provides a schematic illustration of the role of temporal registration in combining repeated probe sweeps. In the illustrated comparison, aligning the recurring features before averaging produces a narrower leading feature, a deeper adjacent valley, and better resolved oscillations than folding about a fixed origin. The inset magnifies the leading edge and illustrates how a relative timing offset can broaden or displace the dominant feature. This schematic explains how misalignment can alter the waveform obtained by averaging repeated periods. Fig. 3(d) displays the averaged signatures for 3, 5, 7, 9, 12, 14, and 16 GHz, obtained after registration within each known frequency class, with vertical offsets added only for clarity. The upward and downward markers identify representative peaks and valleys. Their positions and relative amplitudes, together with the intervening slopes and local oscillations, vary with the input state. These features extend across the complete 5 μs period and provide the waveform information used in the template comparison. Fig. 2 and Fig. 3 thus connect the narrow SBS response and swept probe to the observed temporal morphology. The classification tests below evaluate how the registration rule affects decisions made from the record-level folds.

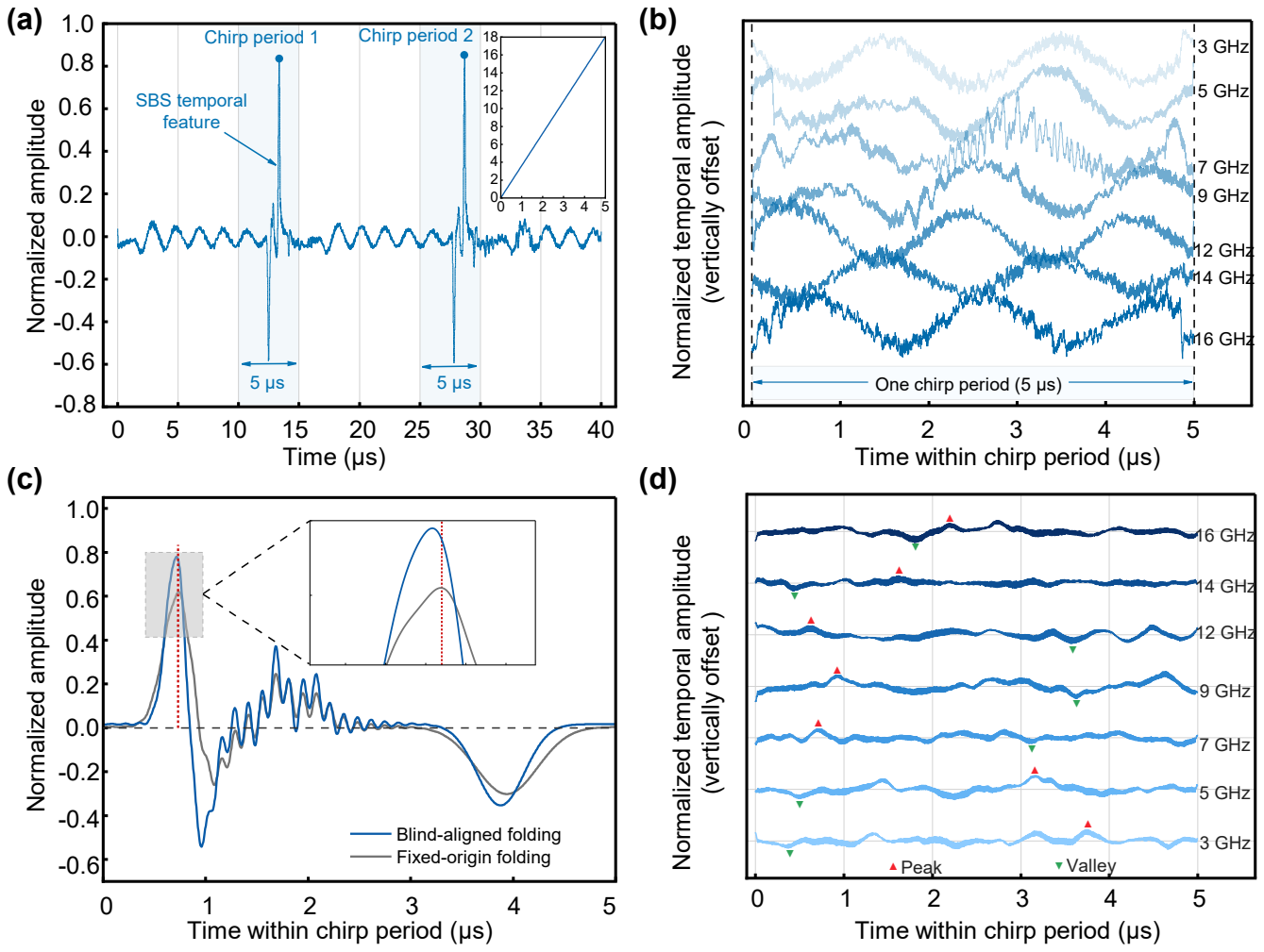

Fig. 3. Formation of the temporal signatures used for microwave frequency sensing. (a) Representative record containing two selected 5 μs probe periods. (b) Responses over one period for the seven representative input states, vertically offset for clarity. (c) Registered folding and folding about a fixed origin; the inset enlarges the leading feature. (d) Averaged signatures for 3, 5, 7, 9, 12, 14, and 16 GHz. Upward and downward markers identify representative peaks and valleys, respectively.

Pairwise correlations between the seven different class templates range from approximately −0.35 to 0.34 [Fig. 4(a)]. For 3 GHz record 00006, the 3 and 16 GHz templates scored 0.488 and 0.021, respectively, giving $\Gamma = 0.466$ from the unrounded scores [Fig. 4(b)]. After class-informed registration, 63/70 records were assigned correctly. In order of increasing input frequency, the correct counts per ten records were 9, 9, 9, 9, 9, 8 and 10. Taking the assigned frequency minus the applied frequency for each record gave a root-mean-square label error (RMSE) of 1773 MHz (1.773 GHz) and a mean absolute error (MAE) of 514 MHz.

The median margin was 0.183 [Fig. 4(c)]. At the retrospectively examined threshold $\Gamma \geq 0.20$, 31/70 records were retained (44.3% coverage), all correctly assigned [Fig. 4(d)]. The excluded set contained 32 correct and seven incorrect labels. Coverage ranged from three to six of ten records per frequency. Nominal 95% Wilson intervals were 80.8%–95.1% for 63/70 and 89.0%–100% for 31/31. These descriptive intervals are conditional on class-informed registration. The latter also uses a cutoff examined on the same data.

On these class-registered folds, peak position gave 15/70 correct and the four quarter-period means gave 28/70. Allowing an additional ±120 bins (±0.60 μs) during full-waveform scoring reduced the number of correct assignments from 63/70 to 32/70. With one common training reference, full-waveform correlation gave 12/70, peak position 11/70 and the four means 13/70. For the 12/70 result, the label RMSE was 5.983 GHz and the MAE was 4.771 GHz.

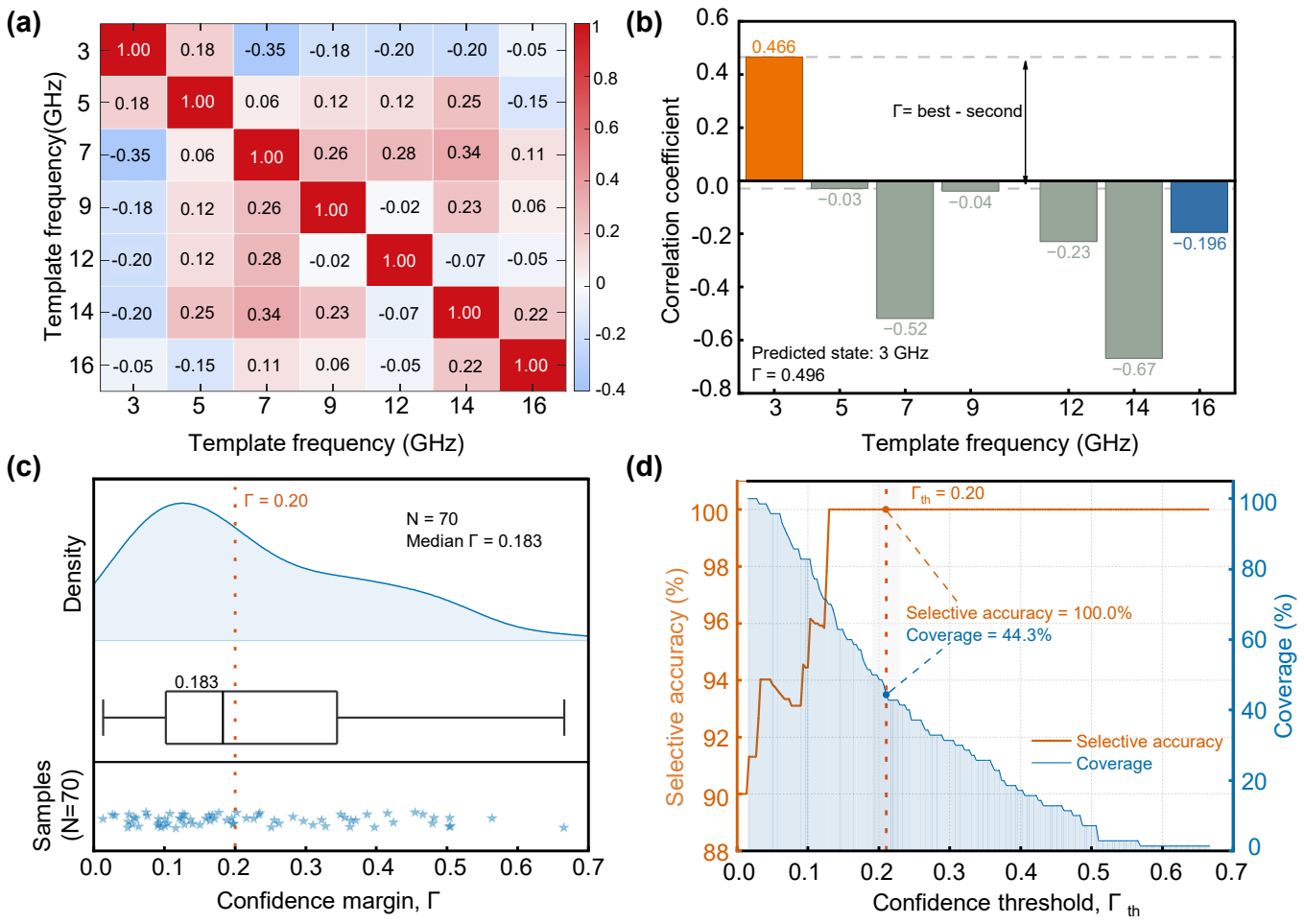

Fig. 4. Multistate microwave frequency sensing through full temporal response encoding. (a) Correlation matrix of the seven calibrated optical signatures. (b) Correlation coefficients for a representative 3 GHz test record, showing the best match, next highest match, and their margin $\Gamma$. (c) Density distribution, box plot, and individual values of $\Gamma$ for 70 separately stored test records; the median is 0.183. (d) Agreement of the retained records and retained fraction versus the threshold $\Gamma_{th}$. At $\Gamma_{th} = 0.20$, 31 records are retained and all agree with their nominal frequencies.

TABLE I summarizes the acquisitions, evaluation units, and outcomes of the static, neighboring-state, and hopping experiments. For the seven static states, each test record is excluded from its class template. The two reported outcomes distinguish alignment within known frequency classes from alignment to a common reference selected from training records alone. The retrospective threshold $\Gamma \geq 0.20$ is evaluated on the folds registered within known classes, with coverage and agreement among retained records reported separately. The neighboring-state experiment uses five 10 ms records, each containing a cycle of five programmed settings near 12 GHz at 50 MHz nominal spacing. Each record contributes nine nonoverlapping 200 μs windows per state, giving 45 windows per state and 225 windows in total. Waveform correlation and a random forest are evaluated using the same training and test records, with one complete record held out in each trial. The hopping experiment analyzes ten 20 ms records using a 20 μs observation window advanced by 5 μs, giving 75% overlap between successive windows. Across these experiments, the optical mapping path remains unchanged, allowing the effects of registration and readout to be examined within the same Brillouin link.

TABLE I
SUMMARY OF THE FREQUENCY STATE SENSING EXPERIMENTS.

| Evaluation | Data | Result |
| --- | --- | --- |
| Seven static states | 70 records; 200 μs each | 63/70 (90.0%) |
| $\Gamma \geq 0.20$ subset | 31/70 retained | 31/31 (100%) |
| Five neighboring states | 45 windows/state; 50 MHz spacing | 191/225 (84.9%) |
| Frequency hopping | 10 records; 20 ms each; 20 μs windows | 5 μs sliding step |

At 12.15 GHz, a selected feature deviated by up to 25 ns from its position on the third static sweep [Fig. 5(a)]. The ideal change in feature separation for a 50 MHz frequency step is 13.9 ns from (6). Fig. 5(b) groups the 21 static frequency pairs by spacing. The stored waveform statistic $S$ is the correlation distance, conventionally $1 - \rho$. At 50 MHz, four pairs gave a mean $S = 0.774$ (sample SD 0.162) and a mean temporal-feature separation of 5.42 ns (sample SD 4.98 ns). The stored pairwise values reproduce all eight group means. The unsmoothed template set used for the original distances could not be identified.

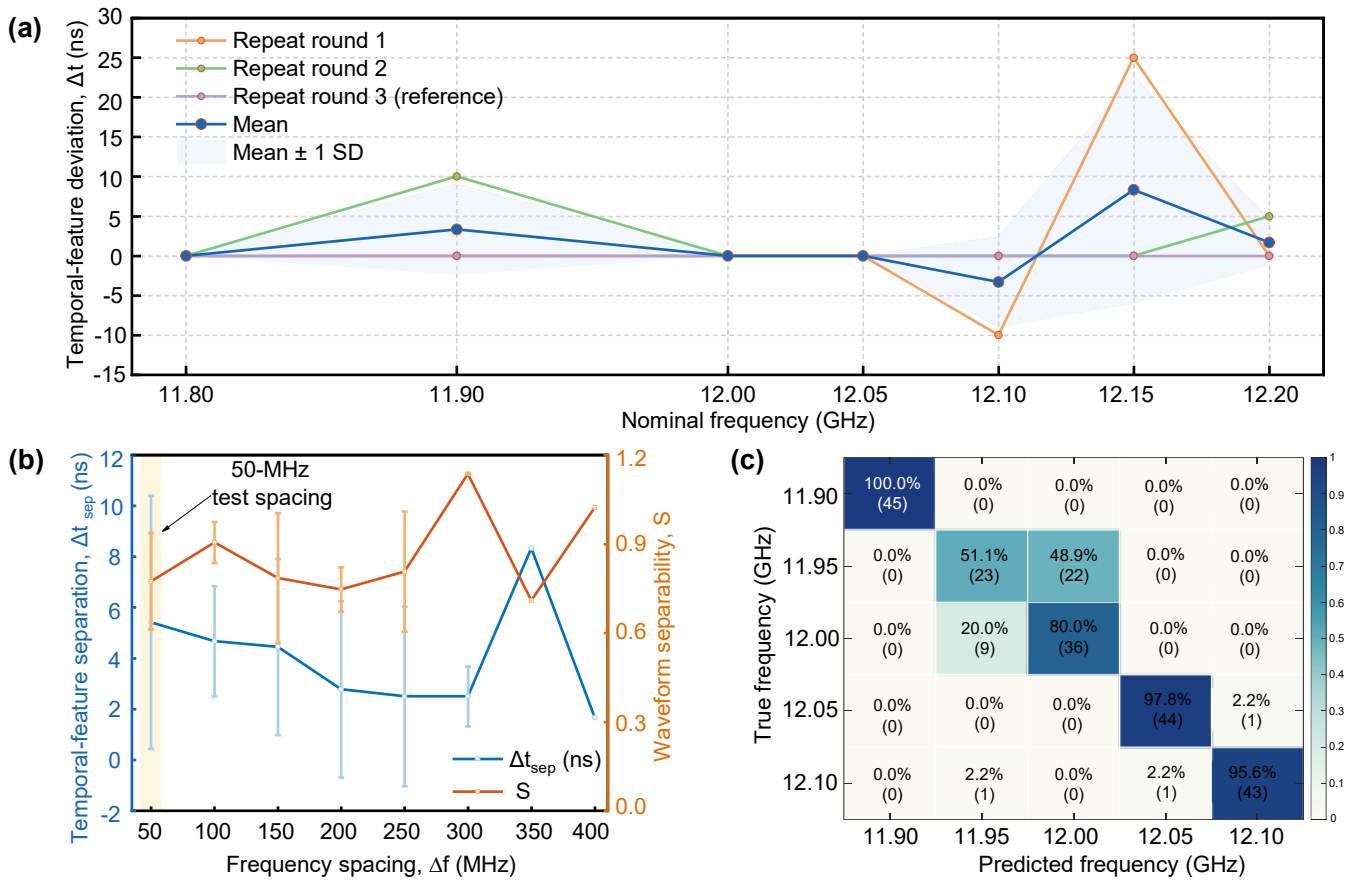

Fig. 5. Evaluation of neighboring frequency states near 12 GHz. (a) Deviation of a selected temporal feature over three repeated measurement rounds relative to the third round; the thick curve and shaded region denote the mean and one standard deviation. (b) Temporal feature separation $\Delta t_{sep}$ and waveform correlation distance $S = 1 - \rho$ versus nominal frequency spacing; error bars show one sample standard deviation where multiple pairs are available. (c) Random-forest confusion matrix for aligned cyclic states S1–S5 with 50 MHz nominal spacing. Rows denote reference cyclic states, columns denote predicted states, and each cell gives the percentage and number of assignments. Each row pools nine 200 μs windows from each of five 10 ms cyclic records, with one record held out per trial. Overall, 191 of 225 analysis windows are assigned correctly, corresponding to 84.9% window-level agreement.

Fig. 5(c) presents the random-forest assignment matrix for aligned cyclic states S1–S5, with 45 analysis windows of 200 μs for each state. The diagonal contains 191 correct assignments among 225 windows, giving an overall window-level agreement of 84.9%. Each of the five 10 ms cyclic records contributes nine windows per state, with one complete record held out from classifier training in each trial. Windows within a dwell remain dependent, and the cyclic alignment was inferred across records before the training/test splits. Recalls for S1–S5 are 100%, 51.1%, 80.0%, 97.8%, and 95.6%, respectively. Of the 34 errors, 22 occur when S2 is assigned to S3 and nine when S3 is assigned to S2. The former occurs in all five held-out records and the latter in three. On the same windows, bounded-lag waveform correlation gives 75/225 correct assignments (33.3%). Under the tested conditions, 50 MHz specifies the nominal spacing of the programmed settings near 12 GHz. The absence of an absolute state marker limits the reported agreement to the aligned cyclic labels. Off-grid accuracy and minimum resolvable spacing remain unmeasured.

The correlation readout is next evaluated with a microwave input that varies with time. Figs. 6(a)–6(c) summarize ten 20 ms records analyzed with a 20 μs window and a 5 μs step. In Fig. 6(a), the blue stepped curve is the programmed frequency sequence, and the orange markers are representative reported states over three repeated hopping cycles. These markers show how the selected labels change alongside the programmed sequence. Fig. 6(b) gives a complementary view of the readout. The upper panel shows the range and smoothed trend of $\Gamma$, together with the exploratory threshold $\Gamma_{th} = 0.20$, while the lower panel shows the local fraction of windows that exceed this threshold. This fraction describes coverage at the selected cutoff, while the margin indicates the separation between the two leading template scores. Fig. 6(c) displays representative correlation vectors for 3, 5, 7, and 14 GHz. The orange stem marks the best match, the blue stem marks the second-highest match, and the gray stems show the remaining candidates; in each panel, the maximum occurs at the reported state. Each 20 μs observation window contains four nominal probe periods, and adjacent decisions share 75% of their samples. A window spanning a hop can contain responses from both adjacent dwells, with much of the same data contributing to subsequent overlapping windows. Because no common transition marker was stored, these records do not establish a transition-error rate or end-to-end latency. The 5 μs interval specifies the analysis step.

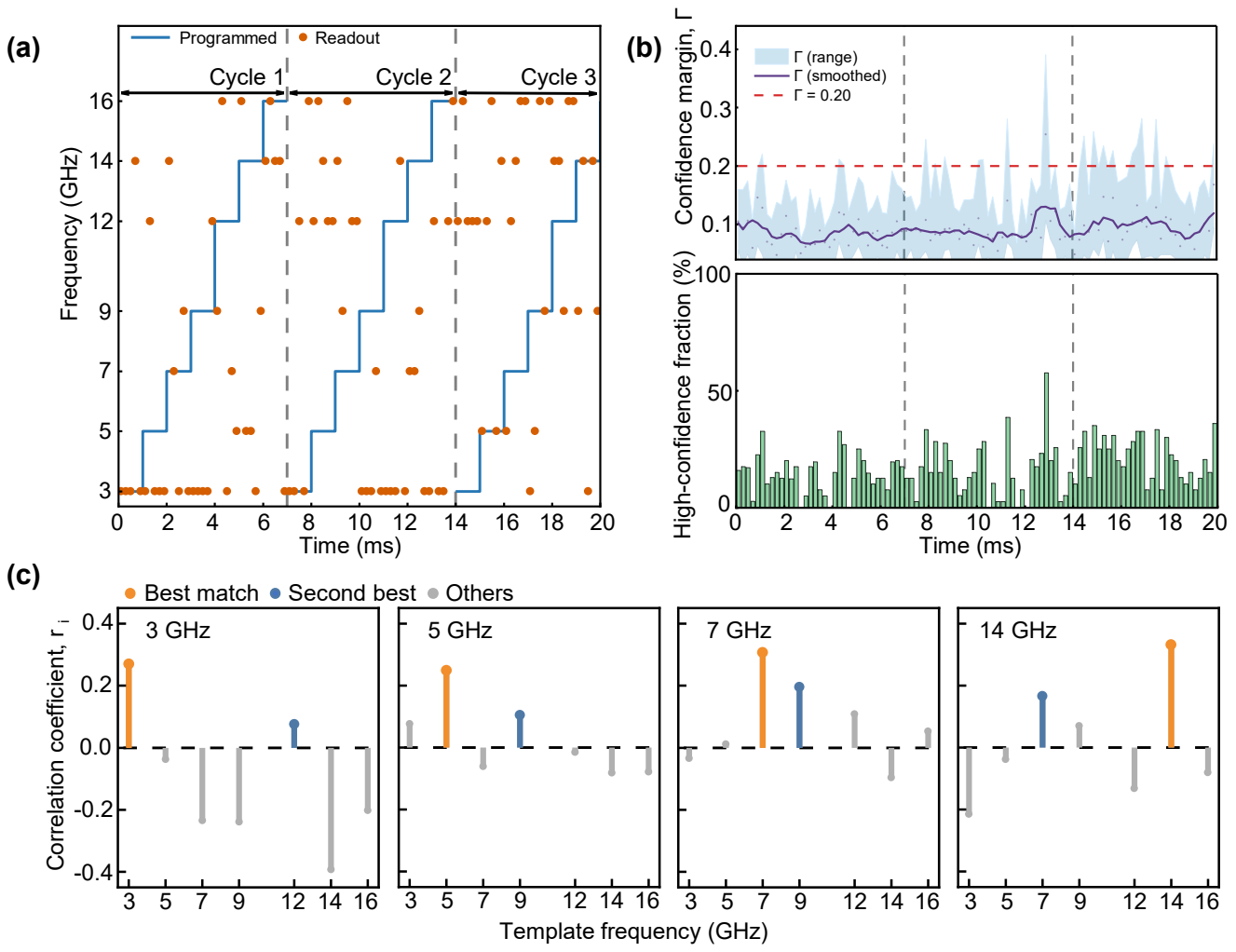

Fig. 6. Windowed readout during programmed microwave frequency hopping. (a) Programmed frequency sequence and representative reported states over three hopping cycles in a 20 ms record. (b) Range and smoothed trend of the correlation margin in the upper panel, and local fraction of windows meeting the exploratory threshold $\Gamma \geq 0.20$ in the lower panel. Vertical dashed lines separate the hopping cycles. (c) Representative correlation vectors for observations labeled 3, 5, 7, and 14 GHz. Orange, blue, and gray stems denote the best, second-highest, and remaining matches, respectively. The observation window is 20 μs and the sliding-window step is 5 μs, giving 75% overlap between adjacent windows. No synchronized RF transition marker was recorded, and the transition-error rate and end-to-end latency were not measured.

Disabling the RF drive removes the pump sideband that carries the input tone. Disabling the EDFA reduces pump excitation, and disabling the AWG removes the probe sweep. Each intervention changed the waveform under fixed detection and acquisition settings [Fig. 7(a)]. Fig. 7(b) shows the mean margin for each run. Averaged across runs, it was 0.113 in normal operation, 0.111 with the RF drive off, 0.101 with the EDFA off, and 0.108 with the AWG off. The distributions overlap despite the changes in waveform shape.

At $\Gamma \geq 0.20$, retained fractions were 17.6% in normal operation, 16.5% with the RF drive off, 13.7% with the EDFA off, and 15.9% with the AWG off [Fig. 7(c)]. Normal and RF-off coverage differed by only 1.1 percentage points. Normalization removes the absolute waveform level, and a residual trace can still favor one template. Under these conditions, the margin provided little discrimination between the signal-present and RF off conditions.

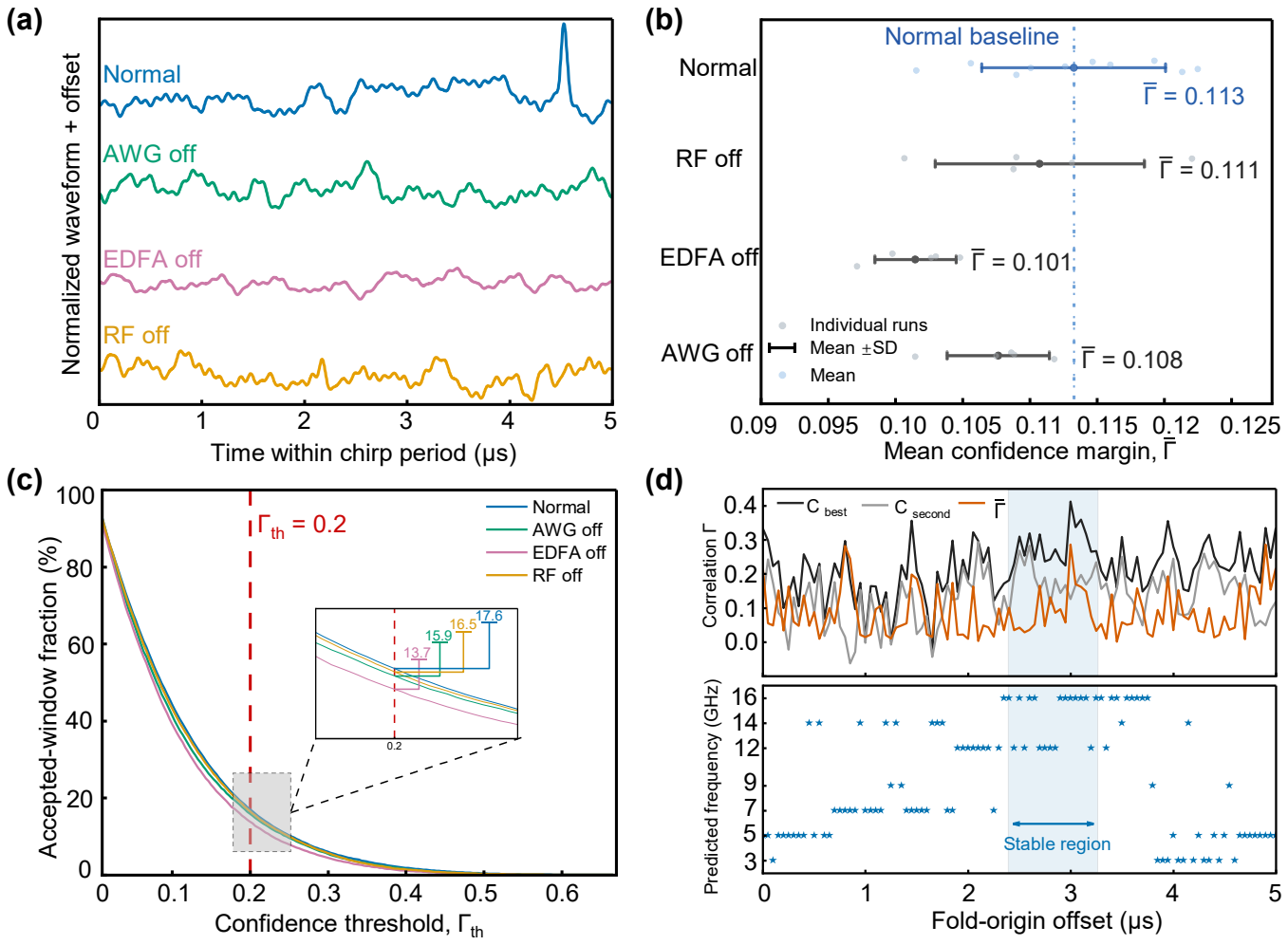

Fig. 7. Link-operation and registration controls. (a) Normalized waveforms in normal operation and with the AWG, EDFA, or RF drive disabled. (b) Mean margin for each run. The bars show the mean ± one standard deviation across runs. (c) Fraction of windows retained versus threshold $\Gamma_{th}$. (d) Leading correlation scores, mean margin, and selected state versus folding origin for a 16 GHz input. The shaded band marks the selected range of folding origins.

Fig. 7(d) further examines the sensitivity of the readout to the folding origin. In the upper panel, the best coefficient $C_{best}$, the second-highest coefficient $C_{second}$, and their margin $\Gamma$ are plotted as the folding origin is scanned over one 5 μs period. The lower panel gives the corresponding reported frequency state. Within the shaded region, the best coefficient is enhanced and the reported states are concentrated at the nominal 16 GHz input. Changing the origin alters the features aligned before averaging. The lag comparison following Fig. 4 shifts already folded waveforms during scoring, testing a separate processing operation.

TABLE II compares the present experiment with representative microwave photonic frequency sensing systems in terms of frequency scope, resolution or calibrated spacing, reported error or agreement, and temporal readout. The ±0.59 MHz [28] and <3 MHz [31] entries describe continuous-frequency errors, while the frequency and time resolutions in [35] were measured separately. Here, seven-state agreement depends on registration (63/70 or 12/70). For the five cyclic states, bounded-lag correlation and a random forest give 75/225 and 191/225 correct assignments, respectively, and 50 MHz denotes nominal programmed spacing. The 5 μs entry denotes the update interval during programmed frequency hopping, with each decision obtained from a 20 μs observation window.

Peak timing offers an economical readout when the relevant feature and mapping branch are identifiable. Full-period correlation also retains the envelope and local oscillations, with computational cost increasing with waveform length, template count, and lag range. Its large advantage over peak timing on class-registered records disappears with a common training reference. Learned readouts require representative labeled training data [33], [34].

Normalization removes a common positive gain and offset but leaves changes in relative waveform structure. The present multistate tests used a nominal RF input of 10 dBm. Their input power range and stability across calibration sessions remain unmeasured. In [30], fixed references acquired at 12 dBm gave two-state counts of 1/6 at 0 dBm, 5/6 at 6 dBm, and 6/6 at 3, 9, and 12 dBm. The 10 μs result was obtained using digitally cropped continuous-tones recordings. All present inputs contained one RF tone at a time, and (8) returns one single-tone label. The minimum gated-pulse duration and simultaneous two-tone recovery remain unmeasured.

TABLE II
COMPARISON WITH REPRESENTATIVE MICROWAVE PHOTONIC FREQUENCY SENSING SYSTEMS.

| Ref. | Method | RF coverage | Resolution / spacing | Error / agreement | Temporal / metric |
| --- | --- | --- | --- | --- | --- |
| [15] | LNOI DIFM | 5-65 GHz | / | RMS ≈300 MHz | Dynamic |
| [18] | TFLN spectrum sensing | 57.5 GHz BW; ≤120 GHz | 350 MHz | / | 100 ns time resolution |
| [25] | bipolar SBS FTTM | 1-34 GHz | 60 MHz | <20 MHz error; RMS <6 MHz | 5 GHz/μs scan |
| [28] | FTTM + FTPM + FNN | 2-20 GHz | / | ±0.59 MHz | Two-step estimate |
| [31] | FTTM + correlation | 2-14 GHz | / | $\lvert$error$\rvert$ <3 MHz | Pulse position |
| [35] | Photonic STFT | 1-9.7 GHz | 100 MHz | / | 0.1 μs time resolution |
| [40] | Multiple FTTM | 7.6-47.4 GHz | <50 MHz | RMS 35 MHz | 50 μs sweep |
| **This work** | Full SBS response | Multi-states | 50 MHz nominal step | 90.0% / 84.9% | 5 μs sliding step |

## IV. CONCLUSION

In summary, full temporal response encoding extends the readout of SBS-based frequency-to-time mapping from isolated timing markers to the distributed morphology of the detected waveform. Under record-level exclusion, zero-lag correlation at a nominal RF input of 10 dBm gave 63/70 correct seven-state assignments (90.0%) after registration within known classes and 12/70 with a common reference selected from training records alone. For five cyclic states near 12 GHz with 50 MHz nominal spacing, bounded-lag correlation and a random forest gave 75/225 (33.3%) and 191/225 (84.9%) correct window labels, respectively. The cyclic records lacked an absolute frequency marker. In the separate static measurements, the ideal temporal displacement of 13.9 ns for a 50 MHz step was smaller than the approximately 25 ns excursion of a selected timing feature. The waveform structure shaped by the fixed electro-optic and detection response provides information through relative timing, envelope shape, extrema, slopes, and local oscillations. Its usefulness for classification depends on registration and readout. The hopping measurements further tracked labels and margins in 20 μs windows advanced by 5 μs, while the input-off controls showed limited discrimination of signal presence by the margin. For full-period template matching, these results identify reproducible temporal registration as a requirement for transferring waveform calibration to unknown microwave inputs within a fixed Brillouin photonic link.

## Disclosures

The authors declare no conflicts of interest.

## Data Availability Statement

Data underlying the results presented in this paper are not publicly available at this time but may be obtained from the authors upon reasonable request.